\documentclass[aps,prd,reprint,amsmath,amssymb,nofootinbib]{revtex4-2}

\usepackage[T1]{fontenc}
\usepackage{microtype}
\usepackage[hidelinks]{hyperref}
\usepackage{bookmark}
\usepackage{xcolor}
\hypersetup{pdftitle={A Gauge Theory Correspondence for the Perturbed Universe}}

\newcommand{\TT}{\mathrm{TT}}
\newcommand{\tr}{\operatorname{tr}}
\newcommand{\dd}{\mathrm{d}}
\newcommand{\cE}{\mathcal{E}}
\newcommand{\LL}{\mathcal{L}}
\newcommand{\HH}{\mathcal{H}}
\newcommand{\PP}{\mathcal{P}}
\newcommand{\HB}{\mathcal{H}_{\mathrm b}}
\newcommand{\FF}{\mathcal{F}}
\newcommand{\GG}{\mathcal{G}}
\newcommand{\av}[1]{\langle #1\rangle}

\begin{document}

\title{A Gauge Theory Correspondence for the Perturbed  Universe}
\author{Yu-Cheng Wang$^{1,3,4}$}
\email
{wangyucheng25@mails.ucas.ac.cn}
\author{Jing-Rui Zhang$^{1,3,4}$}
\email
{zhangjingrui22@mails.ucas.ac.cn}

\author{Tucker Manton$^{1}$}
\email
{tucker_manton@ucas.ac.cn}

\author{Yun-Long Zhang$^{2,1}$}
\email
{zhangyunlong@nao.cas.cn}

\affiliation{$^{1}$ School of Fundamental Physics and Mathematical Sciences,  Hangzhou   Institute for Advanced Study, UCAS, Hangzhou 310024, China. }
\affiliation{$^{2}$ National Astronomical Observatories, Chinese Academy of Sciences, Beijing, 100101, China}
\affiliation{$^{3}$CAS Key Laboratory of Theoretical Physics, Institute of Theoretical Physics, Chinese Academy of Sciences, Beijing 100190, China.} 
\affiliation{$^{4}$Taiji Laboratory for Gravitational Wave Universe(Beijing/Hangzhou), University of Chinese Academy of Sciences, Beijing 100149, China.}

\begin{abstract}
We propose a gauge theory description of a spatially flat Friedmann-Lema\^itre-Robertson-Walker (FLRW) universe at any finite order in cosmological perturbation theory. In the homogeneous limit, two Abelian gauge fields in Minkowski spacetime determine the scale factor through an electromagnetic invariant. Two conserved charges fix the abundances of pressureless matter and radiation, respectively. To describe local anisotropy, we introduce a  medium whose direction-dependent electromagnetic response determines the local light cone. The transverse, traceless part of the difference between the gauge potentials encodes the momentum conjugate to the spatial strain. For our choice of constitutive law and universal metric coupling, the reduced actions of the medium and the FLRW universe agree before perturbative expansion. Their nonlinear dynamics therefore agree order by order as long as the gauge remains regular and the fluids remain smooth. Hubble damping corresponds to the time-dependent electromagnetic response of the medium. The background charges also determine the weights of the fluid stresses that source scalar-induced gravitational waves. Even when the initial gravitational potential and total momentum perturbation vanish, fluid flows with compensating momenta can excite tensor modes. For two tensor waves of equal wave number propagating along orthogonal directions, we recover the polarization dependence predicted by Einstein gravity. 
\end{abstract}

\maketitle
\bookmarksetup{startatroot}
\begingroup
\makeatletter
\def\toc@@font{\fontsize{9}{10.5}\selectfont}
\def\toc@pre{\toc@pre@auto\def\tocleft@pagenum{1.6em}}
\def\l@f@section{\addpenalty{\@secpenalty}\addvspace{.40em plus .5pt}}
\makeatother
\tableofcontents
\endgroup
\renewcommand{\bibfont}{\fontsize{9}{10}\selectfont}

\bookmarksetup{startatroot}
\clubpenalty=10000\widowpenalty=10000\displaywidowpenalty=10000

\section{Introduction}

Can we establish a correspondence between a homogeneous and isotropic Friedmann-Lema\^itre-Robertson-Walker (FLRW) universe and gauge fields in flat spacetime? Can we further extend this correspondence to
an FLRW universe with cosmological perturbations?

Regarding the first question, in conformal time, the geometry of a spatially flat FLRW universe is characterized by a single scale factor~\cite{Ellis,carroll,xFRW}. Although a nonzero classical electromagnetic field generally selects a preferred spatial direction, scalar invariants constructed from its field strength are rotationally invariant. Exploiting this property, we can establish a correspondence between a spatially flat FLRW universe and Abelian gauge fields in Minkowski spacetime~\cite{main2}.

For the second question, extending this correspondence to an inhomogeneous and anisotropic universe presents a new challenge.
Even with an arbitrary spacetime-dependent conformal factor, the metric $g_{\mu\nu}=\mathcal I(x)\eta_{\mu\nu}$ has a vanishing Weyl tensor~\cite{xFRW} and therefore cannot describe the tidal shear
generated by cosmological perturbations. How can gauge fields encode these additional gravitational degrees of freedom and their nonlinear dynamics?

The directional nature of gauge fields suggests a natural way to address this problem. In the homogeneous and isotropic background, we describe cosmic expansion through a scalar electromagnetic invariant, leaving the directional information carried by the gauge fields unused. In the presence of cosmological perturbations, this information can be used to characterize the relative stretching of space along different directions. Motivated by this observation, we assign a pair of Abelian gauge fields to each of three mutually orthogonal axes and relate the gauge fields to the perturbed geometry through the electromagnetic response of a medium. We first study the free propagation of gravitational waves, their generation by scalar perturbations, and their nonlinear interactions with one another. We then examine the conditions under which the correspondence holds at any finite order in cosmological perturbation theory by comparing the actions of the two theories.

\section{Gauge fields and cosmic fluids}
We use the Minkowski metric $\eta_{\mu\nu}=\operatorname{diag}(-1,1,1,1)$.
To avoid confusion with the magnetic field $B$, we denote the two Abelian gauge potentials $A_\mu$ and $B_\mu$ of Ref.~\cite{main2} by $X_\mu$ and $A_\mu$, respectively.
Their field strengths are $F_X=\dd X$ and $F=\dd A$.
We write $F_X^2=(F_X)_{\mu\nu}(F_X)^{\mu\nu}$ and similarly for $F^2$.
For a homogeneous, purely electric configuration of $X_\mu$ with electric field magnitude $\bar E_X>0$ and a fixed reference strength $\cE>0$, we define~\cite{main2}
\begin{equation}
 \bar{\mathcal I}=-\frac{\bar F_X^{\,2}}{2\cE^2}
 =\frac{\bar E_X^2}{\cE^2}=a^2,\qquad
 \bar g_{*\mu\nu}=\bar{\mathcal I}\eta_{\mu\nu}.
 \label{scale}
\end{equation}
Here overbars denote homogeneous backgrounds.
The evolution of $a=\bar E_X/\cE$ depends on the current $J^\mu=\partial_\nu F^{\mu\nu}$ that sources $X_\mu$.
This current is generated by $A_\mu$ and satisfies $\partial_\mu J^\mu=0$ identically.
In this notation, the action reads
\begin{align}
 S[X,A]=\int\!\dd^4x\,\bigg[&
 -\frac{F_X^2+F^2}{4}+X_\mu J^\mu \nonumber\\
 &+\frac{\ell^2}{2}J_\mu J^\mu
 +\frac{\ell^2\Lambda}{24\cE^2}(F^2)^2\bigg].
 \label{src}
\end{align}
Here $\ell>0$ is a length scale, and the quartic coupling fixes $\Lambda$. Reference~\cite{main2} derives the Friedmann equation from this action.

After integration by parts, the Maxwell terms and $X_\mu J^\mu$ combine into $-F_C^2/4$, where $C=X-A$ and $F_C=\dd C$.
The difference gauge potential $C$ obeys the source-free Maxwell equations.
For parallel, homogeneous, purely electric fields, we denote the electric field magnitude associated with $A_\mu$ by $\bar E$. The Maxwell equations then reduce to $(\bar E_X-\bar E)'=0$, with primes denoting conformal-time derivatives.
Initially equal fields thus satisfy $\bar E_X=\bar E=\cE a$ at all times.

Let $\mathcal A(\eta)$ be the component of $A_\mu$ along the common field direction.
Then $\bar E=-\mathcal A'=\cE a$ and the current is $j=\mathcal A''=-\cE a'$.
The background Lagrangian per unit coordinate volume is
\begin{equation}
 L_{\mathrm b}=\frac{\ell^2}{2}(\mathcal A'')^2+
 \frac{\ell^2\Lambda}{6\cE^2}(\mathcal A')^4.
 \label{homB}
\end{equation}
Since only $\mathcal A'$ and $\mathcal A''$ enter Eq.~\eqref{homB}, constant shifts of $\mathcal A$ and conformal-time translations are symmetries.
The corresponding Noether charges are the generalized momentum $p$ and the background energy $\HB$, respectively. Accounting for second derivatives~\cite{Noether,Townsend} gives
\begin{align}
 p&=\frac{\partial L_{\mathrm b}}{\partial\mathcal A'}
 -\left(\frac{\partial L_{\mathrm b}}{\partial\mathcal A''}\right)',\nonumber\\
 \HB&=\mathcal A'p+\mathcal A''\frac{\partial L_{\mathrm b}}{\partial\mathcal A''}-L_{\mathrm b}.
 \label{noetherB}
\end{align}
Substituting Eq.~\eqref{homB} into Eq.~\eqref{noetherB} and defining $\PP=\cE p$ as in Ref.~\cite{main2}, we find
\begin{align}
 \PP&=\ell^2\cE^2(a''-2\Lambda a^3/3),\nonumber\\
 \frac{\ell^2\cE^2}{2}a'^2&=\HB+a\PP+\frac{\ell^2\cE^2\Lambda}{6}a^4.
 \label{charges}
\end{align}
Let $H=a'/a^2$ denote the Hubble parameter and $\bar\rho_m,\bar\rho_r$ the background energy densities of pressureless matter and radiation, respectively.
With $\kappa=8\pi G$, comparison with the Friedmann equation $H^2=\kappa(\bar\rho_m+\bar\rho_r)/3+\Lambda/3$ gives
\begin{align}
& H^2=\frac{2}{\ell^2\cE^2}\left(\frac{\PP}{a^3}+\frac{\HB}{a^4}\right)
                +\frac{\Lambda}{3},\nonumber\\
 &(a^3\bar\rho_m,a^4\bar\rho_r)=\frac{6}{\kappa \ell^2\cE^2}(\PP,\HB).
 \label{fried}
\end{align}
For a given $\Lambda$, $\PP$ and $\HB$ determine the pressureless matter and radiation abundances, respectively.
For positive charges, matter-radiation equality occurs at $a_{\mathrm{eq}}=\HB/\PP$.
With $\Omega_s=\kappa\bar\rho_s/(3H^2)$ and $\Omega_\Lambda=\Lambda/(3H^2)$, spatial flatness implies $\Omega_\Lambda=1-\Omega_m-\Omega_r$.
For $\Lambda>0$, unequal initial fields add $a^{-1}$ and $a^{-2}$ terms to $H^2$~\cite{main2}.
The three-component expansion history thus selects the equal-field branch.

\section{The electromagnetic response in the medium}

We retain the background evolution in Eq. (6) and now allow the electromagnetic response to vary with direction.

\subsection{Effective metric for the medium}
Our starting point is the medium representation of Maxwell's equations in curved spacetime~\cite{Plebanski,xLP,Schuster}.
Erkul and Leonhardt expressed the Arnowitt-Deser-Misner (ADM) constraints and evolution equations in terms of material parameters and studied linear gravitational waves in vacuum~\cite{Erkul}.
Before specifying the action, we use a weak probe to determine the local light cone.
For electric field $\mathbf E_{\mathrm{p}}$, magnetic induction $\mathbf B_{\mathrm{p}}$, electric displacement $\mathbf D_{\mathrm{p}}$, and magnetic field intensity $\mathbf H_{\mathrm{p}}$, we take
\begin{equation}
\begin{aligned}
 \mathbf E_{\mathrm{p}}&=\mathsf A^{-1}\mathbf D_{\mathrm{p}}+V\times\mathbf B_{\mathrm{p}},\\
 \mathbf H_{\mathrm{p}}&=\mathsf A^{-1}\mathbf B_{\mathrm{p}}-V\times\mathbf D_{\mathrm{p}}.
\end{aligned}
\label{probe-constitutive}
\end{equation}
Here $\mathsf A$ is a symmetric positive definite response matrix with $\sigma=\det\mathsf A$, and $V$ describes magnetoelectric coupling~\cite{xGW}.
In geometric optics, Maxwell's equations relate frequency $\omega$ and wave vector~$\mathbf k$ by
\begin{equation}
 (\omega+\mathbf k\cdot V)^2=\mathbf k^T\mathsf A\mathbf k/\sigma.
\label{probe-dispersion}
\end{equation}
Both polarizations share a single light cone~\cite{xOH,Rubilar,xLH}.
Comparing the dispersion relation with the light-cone condition yields the effective line element
\begin{equation}
 \dd s_*^2=\Xi^2\big[-\dd\eta^2+
 \sigma(\dd\mathbf x+V\dd\eta)^T\mathsf A^{-1}
 (\dd\mathbf x+V\dd\eta)\big].
 \label{coframe}
\end{equation}
Conformal invariance of Maxwell theory in four dimensions leaves $\Xi$ undetermined by light propagation~\cite{xMax}.
We assume that all matter probes couple to the same metric.
On uniform-volume slices, we fix the proper volume per unit coordinate volume to $a^3$ using Eq.~\eqref{scale}.
Thus, $\Xi^3\sigma=a^3$ and $\Xi=a\sigma^{-1/3}$.
The perturbed FLRW line element in ADM form is~\cite{ADM,Gour}
\begin{equation}
 \frac{\dd s_{\mathrm{FLRW}}^2}{a^2}=-N^2\dd\eta^2+
 q_{ij}(\dd x^i+\beta^i\dd\eta)(\dd x^j+\beta^j\dd\eta).
\label{adm-line-element}
\end{equation}
Proper time along the normal to each slice satisfies $\dd\tau=aN\,\dd\eta$. The shift is $\beta$ and the spatial metric is $a^2q$.
Matching Eq.~\eqref{coframe} gives the cosmological branch,
\begin{equation}
 N=\sigma^{-1/3},\qquad \beta=V,\qquad
 q=\sigma^{1/3}\mathsf A^{-1}.
 \label{adm-match}
\end{equation}
Thus, $\det q=1$.
Magnetoelectric coupling fixes the shift, and ratios of principal responses determine relative stretching along the axes.
For $\mathsf A=\mathbf{I}_3$ and $V=0$, Eq.~\eqref{coframe} reduces to Eq.~\eqref{scale}.
This algebraic mapping leaves the dynamics unspecified.

\subsection{Gauge fields along three orthogonal axes}
We assign one pair of Abelian gauge fields
to each of three orthogonal material axes labeled
by $I=1,2,3$.
An orthogonal triad of equal field magnitudes
can support an isotropic background~\cite{triad,inflvec}.
We average the three homogeneous actions to
preserve the charge normalization in
Eq.~\eqref{fried}.
On the equal-field branch, the difference
potential $C_\mu^I=X_\mu^I-A_\mu^I$
has vanishing background field strength
in each channel.
We retain the nonzero spatial modes of the
difference potentials and exclude independent
inhomogeneous excitations of the source
potentials $A_\mu^I$.
In coordinates aligned with the material axes,
the electric and magnetic components are
\begin{equation}
 E_{iI}=\partial_iC_0^I-\partial_\eta C_i^I,\qquad
 B_{iI}=\epsilon_{ijk}\partial_j C_k^I.
\label{channel-fields}
\end{equation}
For $\mathsf A=e^{-h}/(1+n)$, Eq.~\eqref{adm-match} gives $N=1+n$ and $q=e^h$.
Uniform-volume slicing implies $h_{ii}=0$, and we choose coordinates with $\partial_i h_{ij}=0$~\cite{Malda}.
On a periodic cell we set the spatial average $\av N=1$ and write $\Delta=\partial_i\partial_i$.
Introducing an independent transverse, traceless (TT) strain rate $w_{ij}$, we replace the vacuum Maxwell term for nonzero difference-field modes by
\begin{align}
 \LL_{\mathrm{em}}={}&
 \frac{E_{iI}(-\Delta)h_{iI}-B_{iI}\epsilon_{ijk}\partial_jw_{kI}}
      {2\kappa\cE}\nonumber\\
 &+\frac{\alpha_e}{2}(\tr E-un)^2\nonumber\\
 &-\frac12(b_i+d\,\delta V_i)\mathsf R_{ij}(b_j+d\,\delta V_j).
 \label{em}
\end{align}
Here $\epsilon_{123}=1$, $b_i=\epsilon_{ijk}B_{jI}\delta^k_I$, and $\delta V_i$ denotes the inhomogeneous part of the shift. We write $h_{iI}=h_{ij}\delta^j_I$ and similarly for $w_{iI}$.
The calibration coefficients $u,d$ are homogeneous and nonzero.
The coefficient $\alpha_e>0$ and positive definite matrix $\mathsf R$ set the electric response and magnetic stiffness, respectively.

We define the electric displacement of the difference fields by $\mathcal D_{iI}=\partial\LL_{\mathrm{em}}/\partial E_{iI}$.
Varying the difference gauge potentials with periodic boundary conditions gives, for $k>0$,
\begin{equation}
 n=\frac{\tr E}{u},\qquad \delta V_i=-\frac{b_i}{d},\qquad
 h_{ij}=\frac{2\kappa\cE}{k^2}\mathcal D^{\TT}_{ij}.
 \label{read}
\end{equation}
The trace of the electric field $\tr E$ fixes the local clock rate, the antisymmetric part of the magnetic field $b_i$ fixes the shift, and the TT part of the electric displacement $\mathcal D^{\TT}_{ij}$ fixes the logarithmic spatial strain.
For $k>0$, variation also gives $w_{ij}=h'_{ij}$ and the momentum $k^2C^{\TT}_{ij}/(2\kappa\cE)$ conjugate to the strain.

\subsection{Action of the medium}
On the equal-field branch, eliminating the cyclic
gauge field $\mathcal A$ at fixed $p$ gives
$L_{\mathrm b}+a\PP$ up to a total derivative.
Adding the conserved energy $\HB$ and
multiplying by $-6/(\kappa\ell^2\mathcal E^2)$,
we obtain the homogeneous contribution of
pressureless matter and radiation from the two
conserved charges,
\begin{equation}
-\frac{6(a\PP+\HB)}
{\kappa\ell^2\mathcal E^2}
=-a^4(\bar\rho_m+\bar\rho_r),
\label{matter-term}
\end{equation}
where we have used Eq.~\eqref{fried}.

To accommodate density perturbations and relative
fluid motion, we replace this homogeneous matter
contribution with the spatial average of the
conserved-current Lagrangian density of the medium~\cite{Brown,Anders},
\begin{equation}
\mathcal L_{\mathrm{med}}=\sum_{s=m,r}
\left[J_s^\mu l_\mu^s-a^4N\rho_s(\nu_s)\right],
\label{fluid-lag}
\end{equation}
where $J_s^\mu$ denotes the conserved particle
number current density of pressureless matter or
the entropy current density of radiation,
and $l_\mu^s$ is the corresponding fluid potential
one-form.
We write
$l_\mu^s=\partial_\mu\varphi_s+
\sum_A\alpha_{sA}\partial_\mu\beta_s^A$,
where $\alpha_{sA}$ and $\beta_s^A$ are Clebsch
potentials accounting for vorticity.
Variation with respect to $\varphi_s$ gives
$\partial_\mu J_s^\mu=0$, ensuring separate
conservation of the particle number of pressureless
matter and the entropy of ideal radiation.
The proper densities are
\begin{equation}
\nu_s=
\frac{\sqrt{-g^*_{\mu\nu}J_s^\mu J_s^\nu}}
{a^4N},
\label{proper-density}
\end{equation}
with $\rho_m=m\nu_m$ and $\rho_r=c_r\nu_r^{4/3}$.
For homogeneous comoving fluids at fixed charges,
the current-potential terms reduce to total
derivatives, and $\mathcal L_{\mathrm{med}}$ recovers the
matter contribution in Eq.~\eqref{matter-term}.

We describe the kinetic and gradient energies
of local deformations by the constitutive law
\begin{equation}
\mathcal L_{\mathrm{def}}
=\frac{a^2}{2\kappa}
\left[
\frac{Q(D-\mathcal H n\mathbf 1_3)}{N}
+NR[q]
\right],
\label{deformation-lag}
\end{equation}
where $\mathcal H\equiv a'/a$ is the conformal Hubble parameter,
$Q(M)=\operatorname{tr}(M^2)
-(\operatorname{tr}M)^2$,
and $R[q]$ is the three-dimensional Ricci scalar
of $q$.
The deformation rate is
$D=\tfrac12q^{-1}(\delta_wq-\mathcal L_Vq)$,
where
$\delta_wq=\left.
\partial_\epsilon e^{h+\epsilon w}
\right|_{\epsilon=0}$
and $\mathcal L_V$ denotes the Lie derivative
along $V$.

Denoting the spatial average over a periodic cell
by $\langle\cdot\rangle$, we obtain the Lagrangian
per unit coordinate volume,
\begin{equation}
\begin{aligned}
L={}&-\frac{3a'^2+\Lambda a^4}{\kappa}\\
&+\left\langle
\mathcal L_{\mathrm{em}}
+\mathcal L_{\mathrm{def}}
+\mathcal L_{\mathrm{med}}
\right\rangle\\
&+P_0^{ij}\left\langle h'_{ij}-w_{ij}\right\rangle.
\end{aligned}
\label{action}
\end{equation}
The first term comes from
$-6L_{\mathrm b}/(\kappa\ell^2\mathcal E^2)$
on the equal-field branch and contains the
background kinetic and vacuum energies.
The homogeneous matter contributions are included
in $\mathcal L_{\mathrm{med}}$.

Since the spatial Laplacian in Eq.~\eqref{em}
annihilates the homogeneous mode ($k=0$),
Eq.~\eqref{read} determines only the inhomogeneous
part of the spatial strain.
To include the homogeneous mode, we introduce
$P_0^{ij}$ as the momentum conjugate to
$\langle h_{ij}\rangle$.
Varying $P_0^{ij}$ enforces
$\langle h'_{ij}\rangle=\langle w_{ij}\rangle$.

We choose the kinetic part of $\LL_{\mathrm{def}}$ so that its sum with the background kinetic term reproduces the ADM kinetic term.
The curvature of $q$ supplies the gradient energy.
This constitutive law is a physical input at finite wavelengths.

\section{Gravitational perturbations in the universe}
For a real TT mode with $k>0$, we denote the difference gauge potential, strain, and strain rate amplitudes by $t,h,w$, respectively.
With a unit polarization tensor and a spatial wave function of unit mean square, Eq.~\eqref{action} gives
\begin{equation}
L_k=
\frac{k^2t}{2\kappa\mathcal E}(h'-w)
+\frac{a^2}{8\kappa}(w^2-k^2h^2)
+L_{\mathrm{int}}.
\label{mode-action}
\end{equation}

The first term identifies $p_h=k^2t/(2\kappa\cE)$ as the momentum conjugate to the strain. The second describes free propagation.
The interaction $L_{\mathrm{int}}$ couples this strain mode to fluid stresses and other strain modes.
We define $\FF$ and $\GG$ as the variational derivatives of $L_{\mathrm{int}}$ with respect to $h,w$, respectively, each divided by $a^2/(4\kappa)$.
Varying $h,w,t$ independently in Eq.~\eqref{mode-action} gives
\begin{equation}
h=-\frac{2t'}{\mathcal E a^2}
+\frac{\mathcal F}{k^2},\qquad
h'=\frac{2k^2t}{\mathcal E a^2}-\mathcal G.
\label{canonical}
\end{equation}
Eliminating $h$ and $h'$ yields
\begin{equation}
t''-2\mathcal H t'+k^2t
=\frac{\mathcal E a^2}{2}
\left(\frac{\mathcal F'}{k^2}+\mathcal G\right).
\label{difft}
\end{equation}
The interactions drive the transverse electromagnetic mode and correct the relation between the difference electric field and the strain by $\FF/k^2$.
The medium action fixes both $\FF$ and $\GG$.

\subsection{Free propagation in an expanding universe}
For free propagation, $\FF=\GG=0$.
Eliminating $h,w$ from Eq.~\eqref{mode-action} gives
\begin{equation}
L_t=\frac{k^2}{2\kappa\mathcal E^2a^2}
(t'^2-k^2t^2).
\label{free}
\end{equation}
The electric and magnetic terms share a time-dependent coefficient, so the local propagation speed remains unity while the mode impedance grows as $a^2$.
The difference gauge potential obeys
\begin{equation}
t''-2\mathcal H t'+k^2t=0.
\label{free-difference-wave}
\end{equation}
Using $h=-2t'/(\cE a^2)$ from Eq.~\eqref{canonical}, we obtain
\begin{equation}
h''+2\mathcal H h'+k^2h=0.
\label{wave}
\end{equation}
This is the tensor equation of general relativity (GR) without anisotropic stress~\cite{GWs}.
At short wavelengths, the strain envelope scales as $a^{-1}$~\cite{xBoyle,Watanabe}. Eq.~\eqref{canonical} then implies that the envelope of $t$ grows as $a$.
During pure radiation domination, the regular solution is $h/h_0=\sin(k\eta)/(k\eta)$~\cite{xTurner}.
Hubble damping thus reflects changes in both impedance and electric field normalization.
The ideal-fluid approximation omits the additional damping from the anisotropic stress of free-streaming particles~\cite{xWein}.

\subsection{Scalar-induced gravitational waves}
Scalar perturbations can generate gravitational waves at second order~\cite{Matar,Ananda,Baumann,Dom}.
For two noncollinear longitudinal waves, both velocities can have components transverse to the sum wave vector $\boldsymbol k=\boldsymbol k_1+\boldsymbol k_2$.
Their quadratic stress can therefore excite a transverse electromagnetic mode.

Observers moving along the slice normal measure a first-order fluid velocity $U_s^i=J_s^i/J_s^0+V^i$, where $J_s^\mu$ is the conserved current density of component $s=m,r$.
The background charges fix the stress weights $g_s=\kappa a^2(\bar\rho_s+\bar p_s)/2$,
\begin{equation}
g_m=\frac{3\PP}{\ell^2\mathcal E^2a},
\qquad
g_r=\frac{4\HB}{\ell^2\mathcal E^2a^2}.
\label{weights}
\end{equation}
Let $\Pi$ denote the TT projector with respect
to $\boldsymbol k$.
For $\mathcal F$ and $\mathcal G$ in
Eq.~\eqref{canonical}, the subscript $SS$
(scalar-scalar) denotes contributions quadratic
in first-order scalar perturbations.
The cubic coupling of two scalar modes to one
tensor mode gives
\begin{equation}
\begin{aligned}
\mathcal F_{SS}&=P-k^2\Pi(VV^T),\\
\mathcal G_{SS}&=2\Pi(n\,\partial_iV_j),\\
P&=4\Pi\sum_sg_sU_sU_s^T.
\end{aligned}
\label{ssfg}
\end{equation}
Collective motion produces $P$ and the kinetic energy of deformation supplies the remaining terms.
Eqs.~\eqref{ssfg} and~\eqref{difft} determine the second-order transverse gauge potential from first-order longitudinal perturbations.

Second-order TT perturbations depend on the slicing~\cite{Hwang,Lu,Gauge,xProj}.
For comparison with GR, we transform to Poisson gauge.
With first-order gravitational potential $\Phi$ and $T=\Phi/\HH$, we have $V=-\nabla T$ and $U_s=v_s+V$, where $v_s$ is the Poisson-gauge velocity.
The second-order transformation $h_{\mathrm{P}}=h+\Pi(VV^T)$ cancels the shift correction from Eq.~\eqref{ssfg} in Eq.~\eqref{canonical}, giving
\begin{equation}
h_{\mathrm{P}}=h_E+\frac{P}{k^2},
\qquad
h_E=-\frac{2t'}{\mathcal E a^2}.
\label{hp}
\end{equation}
Combining the linear constraints of the medium with the equation of motion for the difference gauge potential yields
\begin{equation}
\begin{gathered}
h_{\mathrm{P}}''+2\mathcal H h_{\mathrm{P}}'
+k^2h_{\mathrm{P}}=\Sigma_{SS},\\
\Sigma_{SS}=4\Pi\bigg[
\nabla\Phi\nabla\Phi^T
+\sum_sg_sv_sv_s^T
\bigg].
\end{gathered}
\label{poisson}
\end{equation}
Eq.~\eqref{poisson} agrees with Eqs.~(3.1) and (3.2) of Ref.~\cite{xTrankle} after setting $w=1/3$ and restoring $\kappa$.
The potential gradients are geometric, while each fluid's enthalpy density weights its velocity term.
The contribution of relative motion between matter and radiation also appears in Refs.~\cite{xIso,Kumar}.
Here Eq.~\eqref{weights} relates both weights to electromagnetic charges.

For each incident wave, set the initial density perturbations and $\Phi$ to zero and choose compensating momenta, $g_mv_m+g_rv_r=0$.
The initial velocity stress becomes
\begin{equation}
\sum_sg_sv_sv_s^T
=\frac{g_mg_r}{g_m+g_r}
(v_m-v_r)(v_m-v_r)^T.
\label{relative}
\end{equation}
A similar source arises from relative motion between baryons and cold dark matter~\cite{Guri}.
Whenever Eq.~\eqref{relative} has a nonzero TT projection, relative motion can excite gravitational waves.
For these initial data, $P_i=\Sigma_{SS,i}$, where the subscript $i$ denotes the initial time.
For vanishing initial strain and strain rate,
\begin{equation}
t_i=0,\qquad
t_i'=\frac{\mathcal E a_i^2}{2k^2}\Sigma_{SS,i}.
\label{compensated}
\end{equation}
A nonzero initial difference electric field must cancel the stress contribution to the strain.
Since $h_{{\mathrm{P}},i}''=\Sigma_{SS,i}\ne0$, the wave begins to grow immediately.

\subsection{Gravitational-wave scattering}
Two first-order tensor modes can also source second-order waves~\cite{Gong,xTT,xPM,xChen}.
Each transverse electromagnetic mode deforms the spatial metric.
When two waves meet, the deformation induced by one changes the gradient energy of the other, exciting a transverse mode at the sum wave vector.

We expand $h=h^{(1)}+h^{(2)}+\cdots$ without factorials.
For purely tensor waves, the cubic kinetic terms cancel.
The spatial gradient energy gives
\begin{equation}
\mathcal L_{hhh}
=\frac{a^2}{4\kappa}
\left(h_{ik}h_{jl}-\frac12h_{ij}h_{kl}\right)
\partial_k\partial_lh_{ij}.
\label{cubic}
\end{equation}
This is the three-graviton vertex of GR~\cite{Malda,xMP,Gao}.
Since Eq.~\eqref{cubic} contains only spatial derivatives, $\GG=0$ in this channel.

Consider two transverse waves of equal wave number $k_0$ propagating along the $x$ and $y$ axes, with respective difference gauge potential amplitudes $t_1,t_2$.
The sum mode has $K=\sqrt2k_0$.
Varying Eq.~\eqref{cubic} for the outgoing polarization and using the linear field-strain relation gives an equation driven solely by the incident difference electric fields,
\begin{equation}
t_\lambda''-2\mathcal H t_\lambda'
+K^2t_\lambda
=\frac{2a^2k_0^2C_\lambda}
{\mathcal E K^2}
\left(\frac{t_1't_2'}{a^4}\right)',
\label{tensor-drive}
\end{equation}
where $\lambda=+,\times$ and $C_\lambda$ is the polarization coupling coefficient.

Choose transverse bases $(\hat y,\hat z)$, $(\hat z,\hat x)$, and $((\hat x-\hat y)/\sqrt2,-\hat z)$ for the two incident waves and the sum mode, respectively.
With unit-normalized polarization tensors and incident coefficients $(a_+,a_\times)$ and $(b_+,b_\times)$, we find
\begin{equation}
\begin{aligned}
C_+&=\sqrt2\left(
a_\times b_\times-\frac98a_+b_+
\right),\\
C_\times&=-\frac32
(a_+b_\times+a_\times b_+).
\end{aligned}
\label{pol}
\end{equation}
Reconstructing the outgoing strain from Eqs.~\eqref{canonical} and~\eqref{tensor-drive} yields
\begin{equation}
h_\lambda^{(2)\prime\prime}
+2\mathcal H h_\lambda^{(2)\prime}
+K^2h_\lambda^{(2)}
=k_0^2C_\lambda h_1h_2,
\label{tensor-wave}
\end{equation}
where $h_1,h_2$ are the complex Fourier amplitudes of the incident strains.
Eq.~\eqref{tensor-wave} describes the second-order sum mode of $h$ in $q=e^h$.
Incident scalar perturbations would add mixed sources~\cite{Bari}.
In the additive parametrization of Eq.~(2.1) of Ref.~\cite{xPM}, the first-order tensor enters the spatial metric with a factor of two. In our convention, expanding $q=e^h$ adds $\Pi[(h^{(1)})^2]/2$ to the second-order TT part of $q$.

In these bases, $++$ and $\times\times$ excite only plus polarization, while $+\times$ and $\times+$ excite only cross polarization.
Compare the first two cases at fixed incident amplitudes, phases, and envelopes, with zero initial outgoing strain and strain rate.
Since both cases share the same retarded Green's function, we have at all times
\begin{equation}
h_{\times\times\to+}^{(2)}(\eta)
=-\frac89h_{++\to+}^{(2)}(\eta).
\label{ratio}
\end{equation}
Switching both incident polarizations from plus to cross reverses the sign of the outgoing plus waveform and reduces its amplitude to $8/9$ of its original value.

\section{The action and dynamics at arbitrary order}
Free propagation and the two second-order processes test only the quadratic and cubic actions.
To go further, we compare the unexpanded actions.
For the spatial metric $\gamma_{ij}=a^2q_{ij}$, decompose the extrinsic curvature as
\begin{equation}
\mathcal K^i{}_j
=(H+\delta H)\delta^i{}_j+\sigma^i{}_j,
\qquad \sigma^i{}_i=0,
\label{extrinsic-curvature}
\end{equation}
where $H=a'/a^2$ is the background expansion rate, $\delta H$ its local perturbation, and $\sigma^i{}_j$ the local shear tensor.

Homogeneous fields set the overall expansion, while deformations describe its spatial and directional variations.
Eliminating the auxiliary variables with our constitutive law gives the reduced action per unit coordinate volume,
\begin{equation}
\begin{aligned}
&S_{\mathrm{EM+med}}^{\mathrm{red}}
=\int\!\dd\eta\bigg\{
-\frac{3a'^2+\Lambda a^4}{\kappa}\\
&+\frac{a^4}{2\kappa}
\bigg\langle N\big[
\sigma^i{}_j\sigma^j{}_i
-6(\delta H)^2
+{}^{(3)}R[\gamma]
\big]\bigg\rangle
+\langle\mathcal L_{\mathrm{med}}\rangle
\bigg\}.
\end{aligned}
\label{medium-red}
\end{equation}
The homogeneous fields supply the background kinetic and vacuum energies.
The second term describes local expansion, shear, and gradient energy, with ${}^{(3)}R[\gamma]$ the spatial Ricci scalar.
The last term describes collective fluid motion.

In the same slicing and spatial coordinates, the ADM action for the GR-fluid system reads~\cite{ADM,Gour}
\begin{equation}
\begin{aligned}
S_{\mathrm{GR+fluid}}^{\mathrm{red}}=
\int\!\dd\eta&\bigg\{
\frac{a^4}{2\kappa}
\bigg\langle N\big[
\sigma^i{}_j\sigma^j{}_i
-6(H+\delta H)^2 \\&
+{}^{(3)}R[\gamma]-2\Lambda
\big]\bigg\rangle 
+\langle\mathcal L_{\mathrm{fluid}}\rangle
\bigg\}.
\end{aligned}
\label{grav-red}
\end{equation}
In $\LL_{\mathrm{fluid}}$, the densities, velocities, and equations of state of the pressureless matter and radiation match those of the two components of the medium.

Eqs.~\eqref{medium-red} and~\eqref{grav-red} have identical shear and gradient terms.
The medium separates global expansion from local deformation, whereas the extrinsic curvature combines them.
On uniform-volume slices, $\det q=1$, $\av N=1$, and periodicity imply
\begin{equation}
\langle N\delta H\rangle=0,
\label{mean-expansion}
\end{equation}
so that
\begin{equation}
\left\langle N(H+\delta H)^2\right\rangle
=H^2+\left\langle N(\delta H)^2\right\rangle.
\label{avg}
\end{equation}
Since $a^4H^2=a'^2$, the background and deformation terms recover the full gravitational kinetic energy.
Matching the vacuum and fluid terms, retaining the energy and momentum constraints, and choosing identical boundary terms~\cite{xYork,xGH,xBoundary}, we obtain
\begin{equation}
S_{\mathrm{EM+med}}^{\mathrm{red}}
=
S_{\mathrm{GR+fluid}}^{\mathrm{red}}.
\label{equal}
\end{equation}
This equality holds before any perturbative expansion.
We expand both sides of Eq.~\eqref{equal} about the same FLRW background using standard cosmological perturbation theory~\cite{Bruni,Naka,BruniN}. At each order we obtain
\begin{equation}
S_{\mathrm{EM+med}}^{(n)}
=
S_{\mathrm{GR+fluid}}^{(n)},
\qquad n\geq2.
\label{expand}
\end{equation}
The superscript $n$ denotes the term of degree $n$ in the perturbation amplitudes.
The quadratic action governs linear propagation, the cubic action generates scalar-induced waves and gravitational-wave scattering, and higher powers determine higher-order couplings.
For example, the strain at order $n$ obeys
\begin{equation}
h^{(n)\prime\prime}
+2\mathcal H h^{(n)\prime}
+k^2h^{(n)}
=\Sigma^{(n)},
\label{nth}
\end{equation}
where $\Sigma^{(n)}$ collects nonlinear sources from lower-order perturbations and interactions of degree up to $n+1$.
The propagation equations and sources thus agree order by order.
Homogeneous modes generated at lower orders must be retained for their backreaction on the mean expansion and subsequent perturbations.

For compatible initial data, the medium reproduces GR-fluid dynamics at every finite order as long as the gauge remains regular and the fluids remain smooth.
This result does not require convergence of the perturbation series.

\section{Conclusions and outlook}
In summary, we construct a gauge theory correspondence for the perturbed universe.
An electromagnetic invariant sets the homogeneous scale factor, two charges determine the pressureless matter and radiation abundances, and spatial flatness fixes the dark energy fraction.
At finite wavelengths, the same charges weight fluid stresses in the gravitational-wave source.
The three difference fields encode gravitational waves through the momentum conjugate to the spatial strain.
The evolving impedance governs free propagation, relative fluid motion sources scalar-induced waves, and gradient energy couples tensor modes.
The correspondence relies on the chosen constitutive law and universal metric coupling.

By comparing the reduced actions of the two theories, we extend the above results beyond the specific examples considered here. The coupled system of electromagnetic fields and the medium constructed in Sec. III reproduces the dynamics of the GR–fluid system at every finite order in cosmological perturbation theory. This correspondence holds for matching initial conditions that satisfy the constraint equations of both theories, provided that the chosen gauge remains nonsingular and the fluid evolution remains smooth.

There are numerous interesting directions to pursue. The connection between our construction and established double copy constructions is not immediately apparent. Investigating correspondences between, \textit{e.g.}, Kerr-Schild and Weyl double copy constructions, both at the level of the background and perturbatively, will be very interesting ~\cite{ks,ksCurved,weylD,weylN,weylS,weylEM}.  The Kerr-Schild double copy is understood for de Sitter space \cite{Bahjat-Abbas:2017htu}, but an FLRW metric cannot be written in the Kerr-Schild form. Moreover, the Weyl tensor vanishes for FLRW. Thus the Weyl double copy construction needs to be extended for cosmological spacetimes, which is currently under investigation.

Another question concerns Bern-Carrasco-Johansson (BCJ) relations on perturbed FLRW backgrounds.
Flat-spacetime color-kinematics duality and the amplitude double copy~\cite{bcj,bcj2,square} have motivated studies of curved-background correlators~\cite{bcjAdS,bcjDS,bcjEmbed,bcjSym}.
Our Abelian channels have no nontrivial color factors.
One could seek an equivalent non-Abelian gauge theory and test, starting at four points, whether its kinematic numerators satisfy Jacobi identities while reproducing gravitational-wave exchange, excitations of the medium, and contact terms.
Whether BCJ relations hold in a general perturbed FLRW universe remains open.

\section*{Acknowledgments}
This work is supported by the National Natural Science Foundation of China (Grant No. 12375059), and the Project of National Astronomical Observatories, Chinese Academy of Sciences (Grant No. E4TG6601).

\end{document}